\documentclass[pdflatex,sn-aps]{sn-jnl}

\usepackage{graphicx}%
\usepackage{multirow}%
\usepackage{amsmath,amssymb,amsfonts}%
\usepackage{amsthm}%
\usepackage{mathrsfs}%
\usepackage[title]{appendix}%
\usepackage{xcolor}%
\usepackage{textcomp}%
\usepackage{manyfoot}%
\usepackage{booktabs}%
\usepackage{algorithm}%
\usepackage{algorithmicx}%
\usepackage{algpseudocode}%
\usepackage{listings}%

\theoremstyle{thmstyleone}%
\theoremstyle{thmstyletwo}%

\theoremstyle{thmstylethree}%

\begin{document}

\title[Article Title]{2D-S$^{2}$CG: Structure- and Symmetry-Constrained Two-Dimensional Crystal Generation for Quantum Materials Design}


\author{\fnm{Yi-Chun} \sur{Hung}\email{hung.yi@northeastern.edu}}

\author{\fnm{Ting-Wei} \sur{Hsu}}

\author{\fnm{Qimin} \sur{Yan}}

\author{\fnm{Arun} \sur{Bansil}\email{ar.bansil@northeastern.edu}}

\affil[1]{\orgdiv{Department of Physics}, \orgname{Northeastern University}, \city{Boston}, \postcode{02115}, \state{Massachusetts}, \country{USA}}

\affil[2]{\orgdiv{Quantum Material and Sensing Institute}, \orgname{Northeastern University}, \city{Burlington}, \postcode{01803}, \state{Massachusetts}, \country{USA}}


\abstract{ Structural motifs and crystalline symmetry play a central role in determining electronic properties of quantum materials, yet systematically realizing prescribed motifs with compatible symmetries in experimentally viable two-dimensional (2D) crystals remains challenging. In this connection, we discuss our Structural and Symmetry-constrained Two-Dimensional Crystal Generation (2D-S$^{2}$CG) framework, which is a diffusion-based scheme that generates 2D crystals while simultaneously enforcing layer-group symmetries and prescribed structural motifs. We apply 2D-S$^{2}$CG to the CuO$_2$ plane, Lieb lattice, and kagome lattice motifs, identifying over 1,000 structurally valid, unique, and stable candidates through a seven-stage prescreening. Following structural relaxation using machine-learning interatomic potentials, subsequent density functional theory relaxation confirms 70 structures that preserve or even enhance their layer-group symmetry. Band-structure calculations for selected candidates from each motif recover the characteristic expected electronic features associated with the prescribed lattices, while also revealing additional emergent features in some cases, demonstrating the feasibility of symmetry-preserving motif realization in 2D materials. 2D-S$^{2}$CG provides a foundation for future engineering of motif-derived electronic structures, including heterostructures based on the stacking and twisting of 2D layers.
}

\maketitle
\pagestyle{plain}
\section{Introduction}
\par The physical properties of crystalline materials are intimately tied to their underlying lattice structures. In many cases, the essential low-energy physics is strongly influenced by a characteristic structural motif embedded in the lattice: a recurring local arrangement of atoms with distinctive geometry and connectivity. A prominent example is the CuO$_2$ plane in cuprates, which has long been regarded as central to high-temperature superconductivity \cite{RevModPhys.82.2421, RevModPhys.78.17, RevModPhys.75.473, RevModPhys.66.763, Keimer2015}. Structural motifs also provide a natural bridge between realistic materials and simplified lattice models. For instance, the kagome network in vanadium-based rare-earth metals, AV$_3$Sb$_5$ (A = K, Rb, Cs) \cite{Wilson2024}, captures the key geometric ingredients underlying their superconducting, charge-density-wave, and other correlated phases \cite{Zhou2022,PhysRevB.106.144504,Tazai2023}. Identifying such motifs therefore not only facilitates the understanding and prediction of material properties, but also suggests an inverse strategy for materials design: incorporating prescribed structural motifs into crystals to realize targeted electronic structures and functionalities.

\par Symmetry and dimensionality provide additional constraints on how the structural motifs manifest in electronic and magnetic structures and physical responses, governing phenomena ranging from band topology \cite{TQC_2017, TQC_2D, TCI_2017, PhysRevX.7.041069, ten-fold_2010, RevModPhys.88.035005, RevModPhys.88.021004} to selection rules \cite{Birman1974, Dresselhaus2008, ELLIOTT1960146, 10.1093/oso/9780199582587.001.0001, Loudon01101964, Cracknell01091974, PhysRevLett.81.2462, PhysRevB.103.184302}. Two-dimensional (2D) materials are particularly attractive in this regard. Their reduced dimensionality further enables electronic-structure engineering through stacking and twisting, giving rise to moiré phenomena such as the fractional quantum anomalous Hall effect (FQAHE) \cite{PhysRevX.1.021014, PhysRevX.13.031037, PhysRevB.108.085117, Park2023, Cai2023} and unconventional superconductivity \cite{PhysRevLett.124.167002, PhysRevLett.128.087002, Balents2020, PhysRevX.8.041041, doi:10.1126/science.aav1910, Cao2018, Cao2018_2, Oh2021, Guo2025}, establishing the rapidly developing field of twistronics. Combining moiré engineering with special lattice motifs can enable flat-band multiplicities \cite{PhysRevLett.133.236401, PhysRevB.109.155159} and quantum geometry \cite{tblck, dice_graphene} tunable via twist angle, as well as topological flat bands with large topological invariants \cite{watermill}. Despite these theoretical possibilities, realizing prescribed structural motifs with the required symmetries in viable 2D materials remains challenging.

\par Generative machine-learning (ML) models provide a data-driven approach for materials discovery \cite{xie2022cdvae,jiao2023diffcsp,yang2024unitmat}, which enables efficient exploration of vast chemical and structural spaces beyond workflows relying solely on density functional theory (DFT) calculations, thereby accelerating the search for novel materials \cite{GNoME, MatterGen, c2dbcdvae}. More recently, symmetry-aware generative models have been developed to explicitly respect space-group symmetry, including diffusion-based \cite{jiao2024diffcsp++, symmcd} and transformer-based \cite{crystal_former} approaches, as well as approaches involving their hybrids \cite{SGEquiDiff, slayergen}. Diffusion models are particularly suited for structural inpainting. Unlike autoregressive transformers that rely on a prescribed generation order, diffusion models jointly evolve the crystal degrees of freedom and naturally incorporate structural information such as lattice geometry and inter-site connectivity during denoising. Okabe \textit{et al.} introduced SCIGEN \cite{SCIGEN}, which uses diffusion-based inpainting to embed prescribed structural motifs into generated crystals and identify three-dimensional realizations of Archimedean lattices \cite{Martinez1973, Eddi_2009}. Related approaches \cite{skelegen} further combine the constraints from the prescribed structural motifs and space-group symmetry during generation. Despite these advances, constrained generative models respecting layer-group symmetries, which are explicitly designed for 2D crystals, remain largely unexplored.

\begin{figure}[h]
  \centering
    \includegraphics[width=\linewidth]{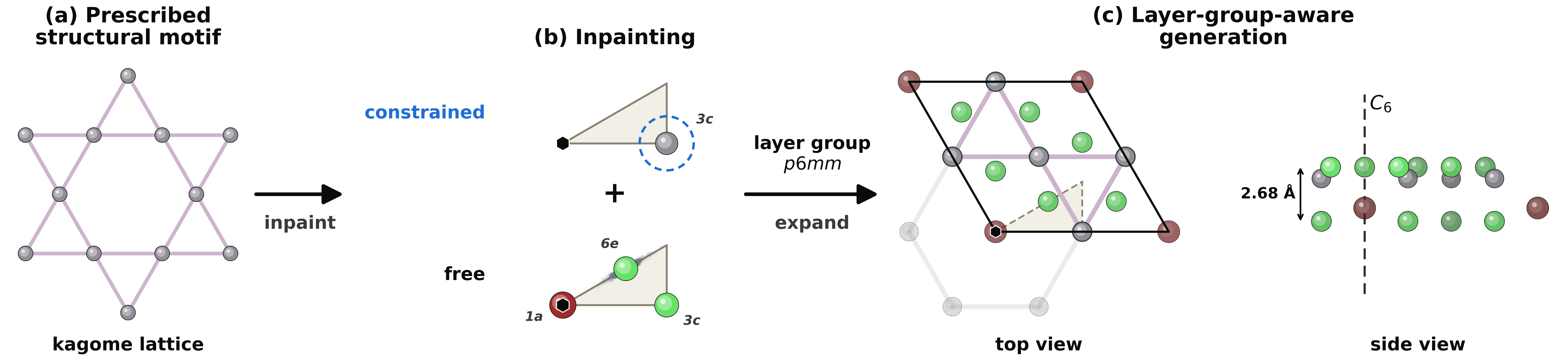}
  \caption{ Schematic workflow of 2D-S$^{2}$CG, illustrated using the kagome candidate V$_3$BrCl$_9$ with layer group $p6mm$ (No. 77), identified during initial constrained-generation studies. \textbf{(a)} Given a structural motif, we first identify layer groups whose allowed Wyckoff positions reproduce the motif and determine the corresponding motif sites within the asymmetric unit. \textbf{(b)} These motif sites are then fixed as the inpainting constraint, while the diffusion model generates the remaining atoms within the asymmetric unit. \textbf{(c)} The complete structure is reconstructed by applying the layer-group symmetry operations, shown in top and side views. Black line marks the cell boundary and the shaded region denotes the asymmetric unit. Periodic images of the motif are shown as pale spheres.
  }
  \label{fig:schematic}
\end{figure}

\par In this work, we discuss our Structural and Symmetry-constrained Two-Dimensional Crystal Generation (2D-S$^{2}$CG) framework. 2D-S$^{2}$CG presents a diffusion model that generates 2D crystals that respect layer group symmetries and incorporates geometric constraints from given structural motifs to target 2D material design (Fig.~\ref{fig:schematic}). 2D-S$^{2}$CG adapts the denoising architecture from SymmCD \cite{symmcd} to generate symmetric 2D crystals and the inpainting scheme from SCIGEN \cite{SCIGEN} to impose structural motifs as geometric constraints during the generation process. We consider examples of crystals constrained by the $\mathrm{CuO_2}$ plane as the key structural motif of cuprate materials \cite{RevModPhys.82.2421, RevModPhys.78.17, RevModPhys.75.473, RevModPhys.66.763, Keimer2015}. Lieb \cite{PhysRevLett.62.1201} and kagome \cite{10.1143/ptp/6.3.306} lattices are also considered as examples of lattice structures with lattice-geometry-induced flat bands, which arise from destructive interference of wave-function amplitudes along hopping paths dictated by the underlying lattice geometry. We generate 360,000 structures with these embedded structural motifs. After undergoing a seven-stage prescreening workflow to ensure structural validity, uniqueness, and stability, 1,079 structures survived. We then identified 102 structures that preserve the required layer group symmetry after structural relaxation using ML interatomic potentials, of which 70 structures preserved or enhanced their layer group symmetry after symmetry-unconstrained DFT relaxation. Compared with unconstrained crystal generation, our approach substantially improves the efficiency of identifying materials with the desired structural motifs and layer-group symmetries. By directly integrating layer-group symmetry into the generation process, 2D-S$^{2}$CG is more naturally suited for 2D materials design compared to the symmetry-aware generative models formulated for three-dimensional space groups.

\section{Results}
\subsection{The denoising diffusion model}\label{sec:diffmod}
\par We now introduce the denoising diffusion models underlying 2D-S$^{2}$CG, which are based on the architecture of SymmCD \cite{symmcd}. A crystal is described by a tuple $\mathcal{C}=(\mathbf{L},\mathbf{X},\mathbf{A})$, where $\mathbf{L}\in\mathrm{GL}(3,\mathbb{R})$, $\mathbf{X}\in[0,1)^{3\times N}$, and $\mathbf{A}\in\{0,1\}^{Z\times N}$ describe the lattice parameters in Cartesian coordinates, fractional coordinates of the constituent atoms, and their species, respectively. Here, $N$ is the number of atoms and $Z$ is the number of possible elements. Since the lattice geometry is invariant under $O(3)$ transformations, $\mathbf{L}$ can be represented by a six-component vector $\mathbf{k}$, which parametrizes a symmetric generator in $\mathrm{Sym}(3,\mathbb{R})$ \cite{jiao2024diffcsp++, symmcd}. The reduced dimensionality and the layer-group symmetry impose additional constraints on $\mathbf{k}$, see Sec.~\ref{sec:model} for details.

\par In crystallography, the \emph{asymmetric unit} \cite{Hahn2002, BURNS2013153} denotes the smallest portion of the unit cell from which the entire crystal structure can be reconstructed through symmetry operations. By exploiting this concept in conjunction with layer-group symmetry, we further reduce the degrees of freedom required to describe $\mathcal{C}$. Given a layer group $G$, the asymmetric unit can be specified by the representative fractional coordinates $\mathbf{x}$ of the occupied Wyckoff positions and their corresponding site symmetries $\mathbf{S}$. The crystal can thus be represented by the tuple $\mathcal{C}=(G,\mathbf{k},\mathbf{x},\mathbf{S},\mathbf{a})$, where $\mathbf{a}$ denotes the atomic species associated with the representative sites. Following Levy \textit{et al.} \cite{symmcd}, we represent site symmetries using generators of the corresponding site-symmetry group associated with different crystallographic axes. In our implementation, each site symmetry is encoded as a $17\times13$ binary representation, where the first dimension indexes the symmetry axis and the second indexes the possible symmetry operations (see Sec.~\ref{sec:model} for details). This generator-based representation captures common symmetry features among the Wyckoff positions across different layer groups, reducing the training-data sparsity that would arise if each Wyckoff position in each layer group were treated independently.

\par The distribution of the 2D crystals $P(\mathcal{C})$ is modeled by \cite{symmcd}:
\begin{equation}
P(\mathcal{C}) = P(G)P(N \mid G)P(\mathbf{k},\mathbf{x},\mathbf{S},\mathbf{a} \mid N,G).
\end{equation}
Accordingly, a symmetric 2D crystal belonging to a given layer group $G$ can be sampled from $P(N \mid G)P(\mathbf{k},\mathbf{x},\mathbf{S},\mathbf{a} \mid N,G)$. Since $P(N \mid G)$ can be readily sampled from the training set, one only needs to learn the conditional distribution $P(\mathbf{k},\mathbf{x},\mathbf{S},\mathbf{a} \mid N,G)$ for 2D crystal generation. We adapt the CSPNet denoising architecture introduced in Jiao \textit{et al.} \cite{jiao2023diffcsp} (see also Levy \textit{et al.} \cite{symmcd}) to learn $P(\mathbf{k},\mathbf{x},\mathbf{S},\mathbf{a}\mid N,G)$ from the 43,023 2D structures in the Alexandria database (Alex2D) \cite{SCHMIDT2024101560, Alex2D, Cavignac_2026, doi:10.1126/sciadv.abi7948} with $E_{\rm hull}<0.2$~eV per atom, which are randomly partitioned into training, validation, and test subsets in 70\%/15\%/15\% ratio. The training set includes structures from all 80 layer groups to provide diverse local atomic environments, interatomic distances, and elemental combinations, while generation is restricted to layer groups with $\alpha=\beta=90^\circ$. Since the lattice parameter along the aperiodic (out-of-plane) direction is physically arbitrary, we fix it to $33.5728$~\AA{} for all structures in the training set, corresponding to $25$~\AA{} of vacuum plus the maximum layer thickness ($8.5728$~\AA{}) in the training set and centering the mean of each layer at $z=0.5$ \cite{slayergen}, where $z$ denotes the fractional coordinate along the aperiodic direction (see Sec.~\ref{sec:model} for details).

\par To evaluate model quality, we generate $10,000$ crystals and subject them to a hierarchical screening workflow (see Sec.~\ref{sec:workflow} for details). From these structures, 54.27\% were found to pass the structural and compositional validity checks. After the subsequent dense-packing, monolayer, and duplicate screening, 34.19\% of all generated structures remained for structural relaxation using ML interatomic potentials, of which 95.35\% converged. Among the 3,248 relaxed structures with an available $E_{\rm hull}$, 53.17\% satisfied $E_{\rm hull}<0.2$~eV per atom. After excluding $E_{\rm hull}$-stable structures for which the $\Gamma$-point phonon demonstrates imaginary acoustic modes (see Sec.~\ref{sec:workflow} for details), 44.77\% of the remaining 3,248 structures satisfied both the $E_{\rm hull}$ and $\Gamma$-point phonon stability criteria, and 29.34\% of the same set additionally satisfied the uniqueness and novelty criteria, thereby qualifying as ML-screened stable, unique, and novel (ML-S.U.N.) structures. Furthermore, 48.58\% of ML-S.U.N. structures preserve their layer group symmetry after structural relaxation using ML interatomic potentials. This provides a reliable unconstrained baseline for the motif-constrained inpainting procedure introduced in the next section.

\subsection{Inpainting structural motifs in 2D crystals}
\par Inpainting, originally developed in image processing \cite{lugmayr2022}, enables partially constrained diffusion sampling without retraining the underlying diffusion model by imposing the prescribed region through the pretrained model and its noise scheduler. Okabe \textit{et al.} \cite{SCIGEN} introduced this strategy for bulk crystal generation, enabling prescribed structural motifs to be embedded into generated crystals through constrained diffusion sampling while retaining the distribution learned by the unconstrained model. The technique first applies the noise schedule to the prescribed structural motif $\mathcal{C}^{(m)}_{0}$ to obtain its diffused states $\mathcal{C}^{(m)}_{t}$ at each diffusion time step $t$ with $0\leq t\leq T$, where $T$ denotes the total number of diffusion steps. During the denoising process, the current constrained structure $\mathcal{C}_{t}$ is denoised to produce an unconstrained proposal $\widetilde{\mathcal{C}}^{(u)}_{t-1}$, which is then combined with $\mathcal{C}^{(m)}_{t-1}$ through a binary mask $\mathbf{m}$ \cite{SCIGEN}:
\begin{equation}
    \mathbf{m}\odot\mathcal{C}^{(m)}_{t-1} +(1-\mathbf{m})\odot\widetilde{\mathcal{C}}^{(u)}_{t-1} \rightarrow \mathcal{C}_{t-1}.
\end{equation}
Here, $\odot$ denotes component-wise multiplication, with $\mathbf{m}=1$ for the constrained components prescribed by the motif and $\mathbf{m}=0$ for the remaining components generated by the diffusion model. Starting from $t=T$, where $\widetilde{\mathcal{C}}_{T}^{(u)}$ is initialized from the unconstrained prior, this denoising-and-masking procedure is iterated until $t=0$ to generate the constrained crystal structures.

\par For a given structural motif, we first identify all layer groups compatible with embedding the motif. A layer group is considered compatible if its symmetry operations can reproduce the prescribed motif. In practice, we focus on motifs with out-of-plane $C_{n}$ symmetry and determine compatibility by examining whether the motif can be constructed from the Wyckoff positions allowed by the candidate layer group. When multiple valid asymmetric-unit representations exist for the same layer group, we choose the one involving the fewest symmetry-independent sites and, among these, the Wyckoff positions with the highest site symmetries. Here, an asymmetric-unit representation refers to the set of occupied Wyckoff positions and their coordinates within the asymmetric unit that reproduces the motif under the layer-group operations. The resulting layer groups and asymmetric-unit representation define the symmetry-compatible structural constraints used during crystal generation. The in-plane lattice constants are determined by the nearest-neighbor separation between the atoms of the targeted structural motif. This separation is sampled from a kernel density estimate (KDE) constructed using the corresponding separations extracted from the training set, which are computed using the Python Materials Genomics (PyMatGen) package \cite{pymatgen}. During generation, we additionally require at least one site to remain unconstrained. Therefore, a symmetry-compatible layer group is excluded if the number of atoms represented in the training set is insufficient to accommodate both the prescribed motif and at least one free atom.

\subsection{Target structural motifs and their electronic features}
\par
\begin{figure}[h]
  \centering
  \centering
    \includegraphics[width=\linewidth]{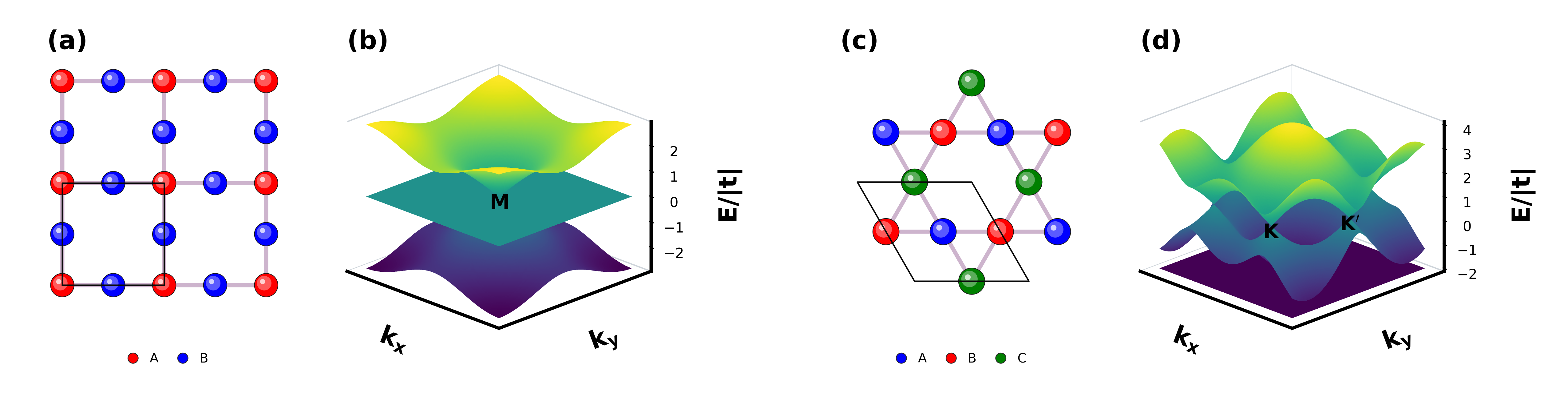}
  \caption{ Schematic lattice structures of \textbf{(a)} the Lieb lattice and \textbf{(c)} the kagome lattice. \textbf{(b, d)} Band structures of the spinless nearest-neighbor tight-binding models on the lattices in \textbf{(a, c)}, respectively. Here, $E$ denotes the energy and $t$ is the nearest-neighbor hopping strength.
  }
  \label{fig:lattices}
\end{figure}

 We demonstrate constrained generation of candidate materials using representative lattice motifs motivated by their characteristic electronic structures and relevance to 2D materials. We first consider bipartite lattices, where a sublattice-number imbalance can generate lattice-geometry-induced flat bands through destructive interference of the wave-function amplitudes \cite{Calugaru2022}, providing a platform for quantum-geometric and interaction-driven phenomena \cite{PhysRevLett.117.045303, dice_HF, flat-exciton}. As representative targets, we consider Lieb lattices \cite{PhysRevLett.62.1201} (Fig.~\ref{fig:lattices}(a,b)) composed entirely of either Au or Ag atoms, together with the CuO$_2$ motif of cuprates. Beyond its prototypical flat band arising from sublattice imbalance, the Lieb lattice is closely connected to the CuO$_2$ planes central to high-temperature superconductivity \cite{RevModPhys.82.2421, RevModPhys.78.17, RevModPhys.75.473, RevModPhys.66.763, Keimer2015}, whose 2D limit has recently been realized experimentally \cite{Luo2026}. We therefore use these motifs to search for new 2D realizations of the Lieb lattice and related compounds that may broaden the 2D cuprate materials family.

\par We next consider the kagome lattice, which hosts both flat bands and van Hove singularities at different fillings (Fig.~\ref{fig:lattices}(c,d)). These characteristic electronic features provide a fertile setting for correlation-driven phenomena, including loop-current order \cite{PhysRevB.106.144504, Tazai2023, PhysRevB.107.045127, Zhou2022} and unconventional superconductivity \cite{Wilson2024, Mielke2022}. Among material realizations, vanadium-based kagome compounds have emerged as a prominent platform, particularly the kagome metals AV$_3$Sb$_5$ (A = K, Rb, Cs), which exhibit a wide variety of correlated electronic phases \cite{Wilson2024,Zhou2022,PhysRevB.106.144504,Tazai2023}. Together with theoretical predictions for monolayer \cite{IM202326,Kim2023} and twisted-bilayer \cite{PhysRevB.100.155421,PhysRevB.111.085137,ingham2025Mkagome,tblck} kagome systems, this motivates us to consider a kagome lattice composed entirely of V sites for constrained generation. While vanadium-based kagome thin films have been realized experimentally \cite{pub.1165232679}, monolayer realizations remain scarce. We therefore use this motif to search for related monolayer compounds within the broader kagome family (see Sec.~\ref{sec:motif_detail} for detailed motif configurations).

\subsection{Constrained generation}
\par For each structural motif, we generate $10,000$ crystals for every compatible layer group and subject these to the hierarchical screening workflow described in in Sec.~\ref{sec:diffmod}. For constrained generation, the ML-S.U.N. structures that preserve the layer-group symmetry are further relaxed without imposing symmetry constraints using DFT simulations and re-examined for monolayer character, structural uniqueness, and retention of the target layer-group symmetry (see Sec.~\ref{sec:workflow} for details). We initialized the DFT relaxations from the generated structures before structural relaxation using ML interatomic potentials, both to reduce the risk of biasing the optimization toward local minima obtained using ML interatomic potentials and to independently validate the ML-based screening results. This successive screening narrows the generated structures to physically plausible, distinct candidates that retain the prescribed structural and symmetry constraints, offering a much more efficient approach than unconstrained generation. Notably, the model generates S.U.N. structures with the prescribed motifs even in layer groups where the training data contain no structures with the same motif geometry and relative species arrangement, demonstrating its ability to generalize beyond observed structural patterns (see Supplementary Information for details \cite{SM}). 

\par The imposed structural-motif constraints substantially reduce the ML-S.U.N. yield by restricting the accessible configuration space during generation. After screening, 211 ML-S.U.N. structures remain for the 2D cuprate motif, 154 for Lieb (Au), 189 for Lieb (Ag), and 525 for kagome. Here, we use Lieb (Au) and Lieb (Ag) to denote the Lieb lattice motif entirely composed of Au and Ag atoms, respectively. We then further examine how these surviving structures are distributed across the compatible layer groups and whether their distributions follow those of the training set. Here, the training percentages are normalized over all training structures in the compatible layer groups, whereas the S.U.N.-related percentages are normalized over the total ML-S.U.N. structures for each motif and therefore measure the contribution of each layer group rather than its per-layer-group success rate.

\begin{figure}[h]
  \centering
  \centering
    \includegraphics[width=\linewidth]{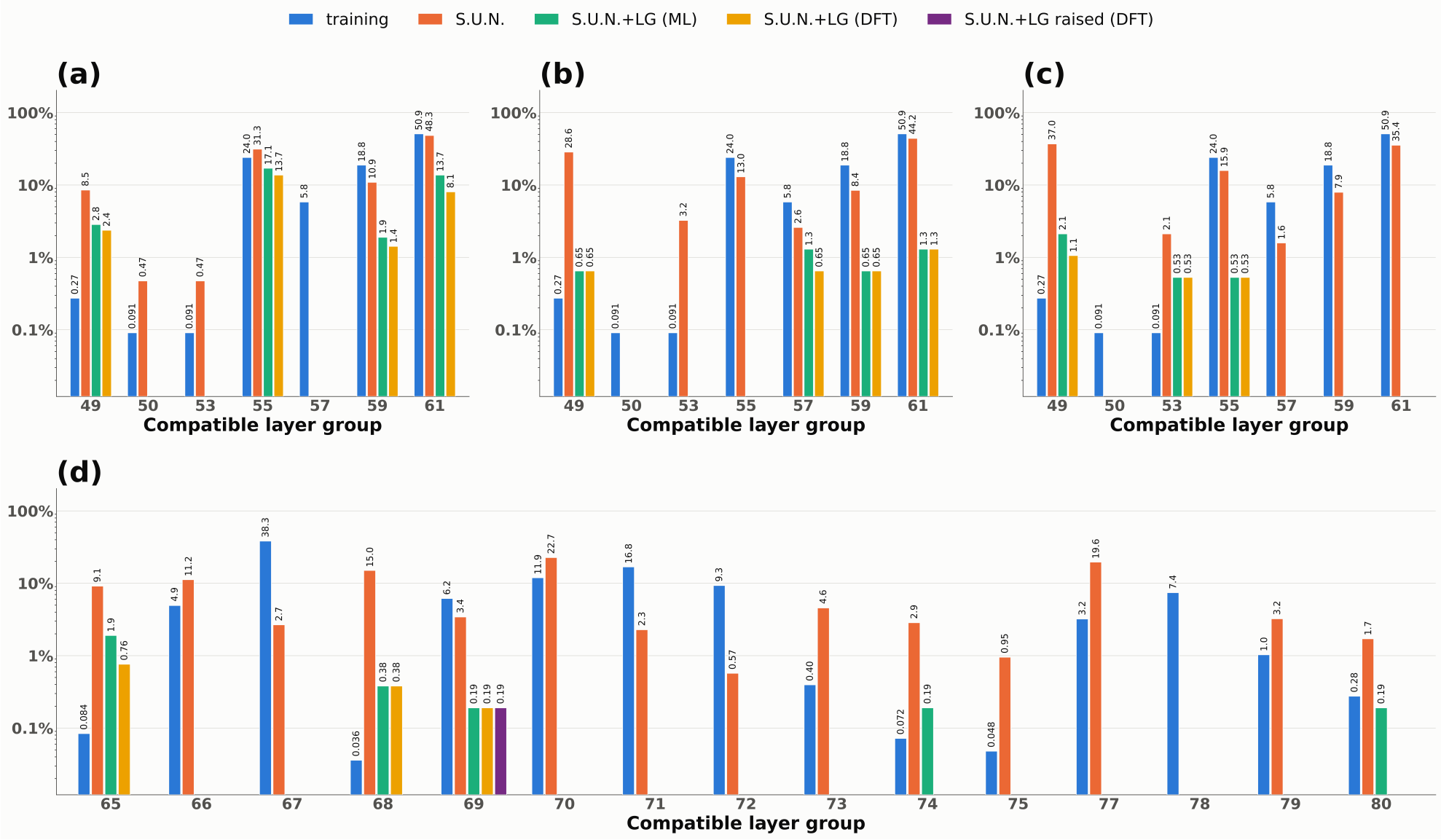}
  \caption{ Layer-group-resolved distributions for \textbf{(a)} 2D cuprate, \textbf{(b)} Lieb (Au), \textbf{(c)} Lieb (Ag), and \textbf{(d)} kagome motifs. Training denotes the fraction of training structures in each compatible layer group, while S.U.N., S.U.N.+LG (ML), and S.U.N.+LG (DFT) denote the corresponding fractions of ML-S.U.N. structures, those retaining the layer group after structural relaxation using ML interatomic potentials, and those retaining it after DFT relaxation, respectively. Training is normalized over all training structures with compatible layer groups, whereas all S.U.N.-related quantities are normalized over the total ML-S.U.N. structures. \textbf{(d)} Structures with changed layer group after DFT relaxation (denoted as S.U.N.+LG raised (DFT)), which are assigned to the resulting layer group. 
 }
  \label{fig:lg_dist}
\end{figure}

\par For the Lieb-lattice (including the 2D cuprate) motifs, compatible layer groups include group numbers 49, 50, 53, 55, 57, 59, and 61. Among these, layer group 61 is the most prevalent in the training set, accounting for 50.9\% of all training structures within the compatible layer groups, and remains among the dominant contributors to the S.U.N. structures across the three motifs (Figs.~\ref{fig:lg_dist}(a-c)). However, the relationship between training prevalence and the symmetry-retaining S.U.N. structures is strongly motif-dependent. For the 2D cuprate motif (Figs.~\ref{fig:lg_dist}(a)), layer group 55 dominates the symmetry-retaining ML-S.U.N. structures, contributing 17.1\% of the total ML-S.U.N. structures despite representing only 24.0\% of the training set. It remains the largest contributor after DFT relaxation, at 13.7\%. For Lieb (Au) (Figs.~\ref{fig:lg_dist}(b)), the sparsely represented layer group 49 (0.27\% in training) instead contributes the largest share of ML-S.U.N. structures (28.6\%). For Lieb (Ag) (Figs.~\ref{fig:lg_dist}(c)), the mismatch is even more pronounced. Layer group 49 dominates the ML-S.U.N. structures (37.0\%) and gives the largest shares of symmetry-retaining ML-S.U.N. (2.1\%) and DFT-relaxed S.U.N. structures (1.1\%). In contrast, the training-dominant layer group 61 produces no symmetry-retaining ML-S.U.N. structures. Thus, the preferred layer groups vary substantially across the motifs and cannot be inferred from their prevalence in the training set.

\par A similar trend is observed for the kagome motif, whose compatible layer groups include group numbers 65--75 and 77--80. Among these, layer groups 67 and 71 are the most and second most prevalent in the training set, accounting for 38.3\% and 16.8\%, respectively (Fig.~\ref{fig:lg_dist}(d)), yet neither contributes any symmetry-retaining ML-S.U.N. structures. In sharp contrast, layer groups 65 and 68 represent only 0.084\% and 0.036\% of the compatible training structures but contribute the two largest shares of symmetry-retaining ML-S.U.N. structures, 1.9\% and 0.38\%, respectively. They also remain the two largest contributors after DFT validation, accounting for 0.76\% and 0.38\% of the total ML-S.U.N. structures, respectively. 

\par Our constrained generation approach substantially improves the sampling efficiency of targeted structural motifs. For all motifs considered here, the exact occurrence rates in unconstrained generation, aggregated over their respective compatible layer groups, are below 0.3\% even before SUN screening or structural relaxation (see Supplementary Information for details \cite{SM}). Beyond the distributional mismatch, the survival of the target layer-group symmetry also changes substantially across the relaxation stages. Only a small fraction of the ML-S.U.N. structures retain their target layer group after structural relaxation using ML interatomic potentials. Among those subsequently examined by DFT, however, most converge while preserving their layer group, with one structure relaxing to a higher-symmetry layer group. Specifically, one structure in the kagome motif changes from layer group 65 to 69 (Fig.~\ref{fig:lg_dist}(d)), representing an increased symmetry. This symmetry enhancement suggests that structural relaxation using ML interatomic potentials may exclude structures that could remain stable and symmetric under DFT relaxation, and that directly applying DFT relaxation to the generated structures could yield additional S.U.N. candidates. 

\subsection{Selected Candidates}
\par We now examine selected candidates to demonstrate the potential of our framework to discover 2D materials hosting motif-derived electronic features. We exclude spin polarization and spin-orbit coupling to focus on orbital effects arising from the underlying crystal structure rather than spin-related effects. Several candidates identified during an initial constrained-generation campaign provide particularly clear realizations of the targeted motifs and are therefore used as representative examples. These candidates are used to illustrate motif-derived electronic structures rather than to quantify the performance of the final model. Their provenance and validation under the final workflow are discussed in the Supplementary Information \cite{SM}. 

\par
\begin{figure}[h]
  \centering
  \centering
    \includegraphics[width=\linewidth]{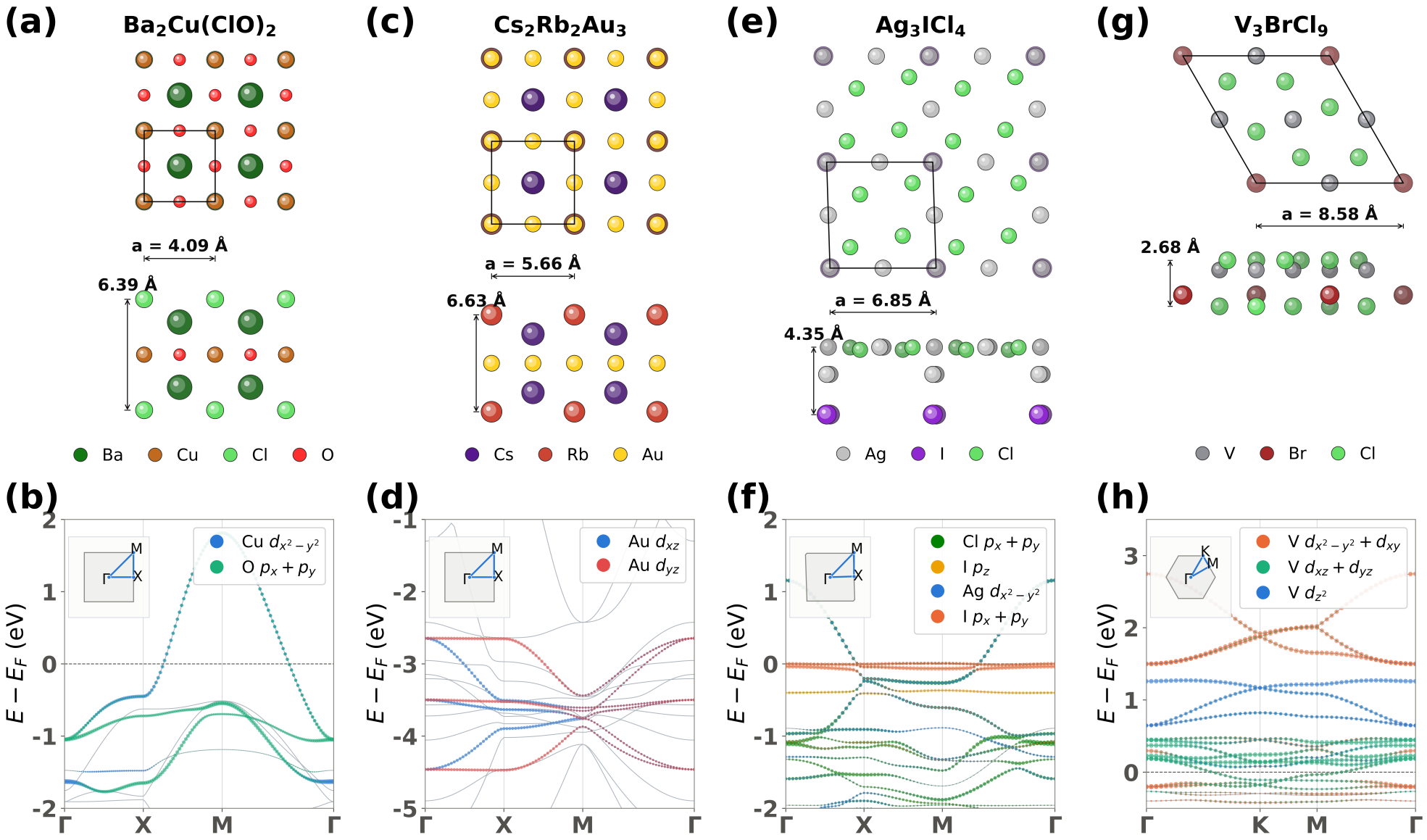}
  \caption{ Top and side views of the DFT-relaxed structures of selected 2D candidates with \textbf{(a)} cuprate, \textbf{(c)} Lieb (Au), \textbf{(e)} Lieb (Ag), and \textbf{(g)} kagome motifs. The corresponding band structures are shown in \textbf{(b)}, \textbf{(d)}, \textbf{(f)}, and \textbf{(h)}, respectively; insets give the $k$-paths in the Brillouin zone.
  }
  \label{fig:BS}
\end{figure}

 Selected crystal structures and orbital-resolved electronic band structures are shown for $\mathrm{Ba_2Cu(ClO)_2}$ for the 2D cuprate motif (Fig.~\ref{fig:BS}(a)), $\mathrm{Cs_2Rb_2Au_3}$ for the Lieb (Au) motif (Fig.~\ref{fig:BS}(c)), $\mathrm{Ag_3ICl_4}$ for the Lieb (Ag) motif (Fig.~\ref{fig:BS}(e)), and $\mathrm{V_3BrCl_9}$ for the kagome motif (Fig.~\ref{fig:BS}(g)). The first two retain layer group 61 after DFT relaxation, whereas $\mathrm{Ag_3ICl_4}$ changes from layer group 49 to 26 and $\mathrm{V_3BrCl_9}$ from 70 to 77. Notably, the symmetry increase of $\mathrm{V_3BrCl_9}$ upon DFT relaxation further supports the possibility that direct DFT relaxation could increase the symmetry-retaining S.U.N. yield. $\mathrm{Ag_3ICl_4}$ has $\gamma=88^\circ$ after relaxation and is included to examine how the characteristic Lieb-lattice electronic structure evolves under this structural distortion.

\par For $\mathrm{Ba_2Cu(ClO)_2}$, the $\mathrm{CuO_2}$ motif exhibits the characteristic band structure of three-dimensional cuprates \cite{PhysRevResearch.3.033157, PhysRevB.100.214502, PhysRevB.99.104511, PhysRevB.97.165131, PhysRevB.92.144511, PhysRevB.82.125107, PhysRevB.78.035132, PhysRevB.72.054519}, with a dispersive band crossing the Fermi level and forming a saddle point near the $X$ point (Fig.~\ref{fig:BS}(b)). This near-Fermi-level band is dominated by the hybridized Cu-$d_{x^2-y^2}$ and O-$p_{x,y}$ orbitals, as expected. 

\par For $\mathrm{Cs_2Rb_2Au_3}$, the Au-$d$-orbital-derived bands retain a recognizable Lieb-like three-band structure with a relatively flat band and a massive pseudospin-1-Dirac-cone-like structure near the $M$ point (Fig.~\ref{fig:BS}(d)). For clarity, only the contributions from representative orbitals Au-$d_{xz}$ and Au-$d_{yz}$ are shown in the main text, while the complete orbital decomposition is provided in the Supplementary Information \cite{SM}. The idealized feature is broadened by mixing among the $d$ orbitals of Au and by hybridization with $s$ orbitals of Rb and Au and Au-$p$ orbitals, which shifts the Au-$d$-orbital-derived bands away from the Fermi level and modifies the band dispersion near the Fermi level. 

\par For $\mathrm{Ag_3ICl_4}$, the characteristic ideal Lieb-lattice dispersion is strongly modified by the material-specific orbital environment. Rather than yielding a single canonical Lieb flat band, however, the Ag-derived states develop a richer low-energy structure consisting of a twofold crossing at the $X$ point and a comparatively flat band along the $X$--$M$ direction, primarily formed by hybridized Ag-$d_{x^2-y^2}$ and Cl-$p_{x,y}$ orbitals (Fig.~\ref{fig:BS}(f)). The I-$p$ states further hybridize with these bands while remaining relatively weakly dispersive across the Brillouin zone, with the I-$p_z$ manifold shifted to lower energy than the I-$p_{x,y}$ states. Thus, although the canonical Lieb-lattice flat-band structure is not directly retained, the generated material exhibits an unexpectedly rich combination of flat and crossing bands arising from the interplay between the prescribed lattice geometry and material-specific orbital hybridization.

\par For $\mathrm{V_3BrCl_9}$, the V-$d$ orbitals exhibit distinct kagome-derived band structures (Fig.~\ref{fig:BS}(h)). The V-$d_{x^2-y^2}/d_{xy}$ manifold is well described by a kagome model with substantial next-nearest-neighbor hopping, with $t_2/t_1\sim0.9$ \cite{Duan2024}, whereas the V-$d_{z^2}$ bands more closely resemble the nearest-neighbor kagome limit with $t_2/t_1\ll1$. Here, $t_2$ and $t_1$ are the strengths of next-nearest-neighbor and nearest-neighbor hopping, respectively. Since the halide atoms lie outside the V-plane, their $p$ orbitals hybridize strongly with V-$d_{xz}/d_{yz}$ states. This hybridization shifts the $d_{x^2-y^2}/d_{xy}$ and $d_{z^2}$ kagome-derived manifolds above the Fermi level, while the states near $E_F$ are instead dominated by mixed halide-$p$ and V-$d_{xz}/d_{yz}$ character. The same hybridization also obscures the characteristic dispersions expected from either the vanadium-based kagome lattice or the halide-based snub-hexagonal network. Nevertheless, the orbital-resolved bands retain clear kagome-derived signatures, demonstrating that the prescribed motif remains encoded in the electronic structure despite substantial material-specific hybridization. Together with the quantitative results obtained from the final model, these selected examples illustrate that constrained generation can access structurally viable materials with distinctive motif-derived electronic features.

\section{Discussion}
\par We demonstrate that symmetry-constrained generation can be extended to 2D materials while explicitly preserving layer-group symmetry and prescribed structural motifs, with substantially higher motif-sampling efficiency than unconstrained generation. In this connection, we show that our 2D-S$^{2}$CG framework can efficiently generate stable 2D crystals belonging to several material families, which are well-known to host characteristic electronic phenomena, as illustrative examples of targeted searches for new realizations and compositional variants of functional motifs. DFT relaxation is shown to preserve and even enhance the layer-group symmetry in some cases, suggesting that the reported S.U.N. yield may be conservative. Since only structures retaining their layer-group symmetry after structural relaxation using ML interatomic potentials are passed to DFT, directly relaxing generated structures with DFT without this ML prescreen could recover additional S.U.N. candidates. The present yield should therefore be regarded as a proof-of-principle baseline under a conservative selection criterion. Our study thus establishes the feasibility of layer-group-preserving, motif-constrained generation in 2D materials while leaving room for further improvement in candidate recovery and validation.

\par A promising direction for future work is to extend the framework toward inverse design of motif-derived electronic properties. Recent three-dimensional studies have shown that electronic-structure information can identify structural motifs associated with targeted electronic features and subsequently guide motif-constrained materials generation \cite{skelegen}. As detailed electronic-structure data become more widely available for 2D materials, this information could be incorporated to target not only motif-derived electronic features but also their energetic alignment, for example, by favoring characteristic bands near the Fermi level. The electronic structures of the predicted 2D materials could be further engineered by creating heterostructures through stacking and twisting of 2D layers.

\section{Methods}
\subsection{Details of the denoising diffusion model}\label{sec:model}
\par The denoising diffusion model underlying 2D-S$^{2}$CG employs a modified CSPNet architecture \cite{symmcd} with a hidden dimension of 512 and 4 message-passing layers. Following Jiao \textit{et al.} \cite{jiao2024diffcsp++}, the lattice can be parameterized through $\mathbf{L}=\exp(\mathbf{S})\mathbf{Q}$, with $\mathbf{Q}\in O(3)$ and $\mathbf{S}\in\mathrm{Sym}(3,\mathbb{R})$. Since the overall $O(3)$ transformation does not affect the lattice geometry, we factor out $\mathbf{Q}$ and obtain $\mathbf{S}$ by $\mathbf{S}=\log\left(\mathbf{L}\mathbf{L}^{T}\right)/2$, where the lattice vectors are represented as rows of $\mathbf{L}$. The symmetric matrix $\mathbf{S}$ is represented by a six-component vector $\mathbf{k}\in\mathbb{R}^{6}$ in the basis $\mathbf{B}_{1}=\left(\begin{smallmatrix}0&1&0\\1&0&0\\0&0&0\end{smallmatrix}\right)$, $\mathbf{B}_{2}=\left(\begin{smallmatrix}0&0&1\\0&0&0\\1&0&0\end{smallmatrix}\right)$, $\mathbf{B}_{3}=\left(\begin{smallmatrix}0&0&0\\0&0&1\\0&1&0\end{smallmatrix}\right)$, $\mathbf{B}_{4}=\left(\begin{smallmatrix}1&0&0\\0&-1&0\\0&0&0\end{smallmatrix}\right)$, $\mathbf{B}_{5}=\left(\begin{smallmatrix}1&0&0\\0&1&0\\0&0&-2\end{smallmatrix}\right)$, and $\mathbf{B}_{6}=\left(\begin{smallmatrix}1&0&0\\0&1&0\\0&0&1\end{smallmatrix}\right)$, with $\mathbf{k}_i={\rm tr}[\mathbf{S}\mathbf{B}_i]/{\rm tr}[\mathbf{B}_i\mathbf{B}_i]$. Since the aperiodic (out-of-plane) lattice direction in a 2D crystal primarily provides vacuum separation rather than a physical lattice degree of freedom, we fix this during diffusion. In the present implementation, we take the $z$ axis to be normal to the layer and restrict the model to layer groups 3--7 and 19--80, where $\alpha=\beta=90^\circ$. This is consistent with our focus on high-symmetry planar motifs and allows the fixed aperiodic lattice parameter to be imposed as an exact linear constraint in $\mathbf{k}$. Accordingly, $\mathbf{k}_6$ is excluded from diffusion during training and reconstructed at each step as $\mathbf{k}_6=2\mathbf{k}_5+\log c_{\mathrm{fixed}}$, with $c_{\mathrm{fixed}}=33.5728$~\AA{}. For other layer groups (1--2 and 8--18), the same fixed-$c$ condition can in principle be formulated exactly, but it becomes a coupled nonlinear constraint among the multiple components of $\mathbf{k}$ and is left for future work. The remaining constraints on $\mathbf{k}$ are imposed according to the Bravais-lattice conditions associated with each layer group. For the triclinic layer groups 1--2, no additional constraint is imposed on $\mathbf{k}$. For the monoclinic layer groups, $\mathbf{k}_{2}=\mathbf{k}_{3}=0$ is imposed for layer groups 3--7 and $\mathbf{k}_{1}=\mathbf{k}_{2}=0$ for layer groups 8--18. We impose $\mathbf{k}_{1}=\mathbf{k}_{2}=\mathbf{k}_{3}=0$ for the orthorhombic layer groups 19--48, $\mathbf{k}_{1}=\mathbf{k}_{2}=\mathbf{k}_{3}=\mathbf{k}_{4}=0$ for the tetragonal layer groups 49--64, and $\mathbf{k}_{1}=-\frac{1}{4}\log 3$ with $\mathbf{k}_{2}=\mathbf{k}_{3}=\mathbf{k}_{4}=0$ for the hexagonal layer groups 65--80 \cite{jiao2024diffcsp++}. The constrained lattice components are correspondingly excluded from the lattice loss.

\par The fractional coordinate diffusion combines the periodic treatment of Levy \textit{et al.} \cite{symmcd} with the aperiodic prescription of Chang \textit{et al.} \cite{slayergen}. The in-plane fractional coordinates $(x,y)$ follow a wrapped-normal schedule with $\sigma_0=0.005$ and $\sigma_T=0.5$ and are wrapped modulo one. The aperiodic $z$ coordinate is rescaled to unit variance for neural-network input and encoded using continuous random Fourier features with frequencies sampled from a standard normal distribution. For the diffusion process, $z$ remains fractional but is diffused without wrapping, with its Gaussian noise scale specified in real-space units and increased log-uniformly to a maximum value of $\sigma_{T,z}=45$~\AA{}, as determined from the training set. This scale is converted to fractional units through $\sigma_{t,z}^{\rm frac}=\sigma_{t,z}/c_{\mathrm{fixed}}$, and the $z$ perturbation is made center-of-mass free to keep each layer centered at $z=0.5$. In the reverse process, the periodic and aperiodic coordinates are likewise updated using the respective score normalizations and noise scales of Levy \textit{et al.} \cite{symmcd} and Chang \textit{et al.} \cite{slayergen}, with predictor--corrector stochastic sampling \cite{songsde} performed at a signal-to-noise ratio of $0.4$ and the injected $z$ noise remaining center-of-mass free at every reverse step. Two additional constraints are introduced to stabilize the $z$ channel. First, the Langevin corrector step along $z$ is capped as $\Delta_z\leq[\sigma_{t,z}^{\rm frac}]^2$. Second, for a Wyckoff position with a free parameter along $z$, the projected value is restricted to $\mu \pm 1.3\max\left(\lvert p_1-\mu\rvert,\lvert p_{99}-\mu\rvert \right)$, where $\mu$, $p_1$, and $p_{99}$ are the mean, first percentile, and 99th percentile, respectively, for the corresponding layer-group, Wyckoff-position, and multiplicity class from the full training set.

\par Following Levy \textit{et al.} \cite{symmcd}, site symmetries obtained from the International Tables for Crystallography \cite{Kopsky2010} are represented by generators associated with 15 crystallographic axis-slots and 13 possible symmetry operations. In our implementation, the representation is extended to $17\times13$ to account for the hexagonal basis. The PyXtal-based convention \cite{pyxtal} inherited from SymmCD contains legacy slots corresponding to $[1\bar{2}0]$ and $[2\bar{1}0]$, whereas our Cartesian axis-matching procedure additionally contains the $[120]$ and $[210]$ directions. We therefore preserve the original 15 slots for indexing compatibility and append these two directions as auxiliary matching slots.

\subsection{Seven-stage screening workflow and ML-S.U.N. structures}\label{sec:workflow}
\par \noindent\textbf{Stage 1} We remove the structures that are not charge neutral, where the charge neutrality is determined by the SMACT package \cite{smact}, which accepts a composition whenever some assignment of the tabulated oxidation states of its constituent elements is simultaneously charge balanced and consistent with the Pauling electronegativity ordering. Elemental and all-metallic compositions are accepted without this test. 

\noindent\textbf{Stage 2} We require every atomic nearest-neighbor distance to lie between $0.5$ \AA{} and $7.5$ \AA{} \cite{slayergen}. The surviving structures are regarded as passing the validity check.

\noindent\textbf{Stage 3} To further exclude unrealistic structures that are too densely packed, we compute the ratio of the minimum-image distance $d_{ij}$ between every pair of atoms to the sum of their covalent radii $r_i,r_j$ recorded in the Atomic Simulation Environment (ASE) \cite{ase-paper}, 
\begin{equation}
\rho = \min_{i<j} \frac{d_{ij}}{r_i + r_j}, 
\end{equation} 
and discard structures with $\rho < 0.809$. We set the threshold to the first percentile of $\rho$ evaluated over the training set.

\noindent\textbf{Stage 4} We require each structure to consist of a monolayer, obtained from the bonding-graph dimensionality analysis of Larsen \textit{et al.} \cite{PhysRevMaterials.3.034003} as implemented in ASE. The bond-cutoff scale $k = 2.342$ is calibrated from the training set as $1.05$ times the 99th percentile of the minimum $k$ required to form a single 2D component.

\noindent\textbf{Stage 5} Duplicate structures are discarded. We first identify candidate duplicates by requiring the same reduced chemical formula, and then the remaining candidate pairs are compared using the \texttt{StructureMatcher} algorithm implemented in PyMatGen, with tolerances of $20\%$ on the lattice parameters, $5^{\circ}$ on the lattice angles, and $0.3$ on the site positions. Two structures are considered identical if the normalized root-mean-square atomic displacement under the optimal lattice and site mapping is smaller than $0.3$. Structures identified as duplicates are represented by the first structure in the sequence, while the remaining structures are discarded.

\noindent\textbf{Stage 6} Unique structures are repadded along the aperiodic direction to fix the vacuum layer thickness to $25$ \AA{} before being assessed for thermodynamic and dynamical stability. The repadded structures are relaxed with the \texttt{orb\_v3\_conservative\_inf\_mpa} ML interatomic potential \cite{orbv3_2025} using the FIRE algorithm \cite{PhysRevLett.97.170201}, with a force convergence tolerance of $0.005$ eV/\AA{} and a maximum of $500$ steps. Only the atomic positions are relaxed, with the lattice held fixed throughout, so the assessment isolates the quality of the generated atomic positions. Structures whose relaxation does not converge within this limit are treated as unstable. Thermodynamic stability is evaluated using convex hulls constructed for each chemical system from the GGA/GGA$+$U entries in the Materials Project (database release v2026.04.13; obtained by API queries) \cite{10.1063/1.4812323}, which serves only as rough guidance for 2D materials rather than an accurate assessment. The relaxed structure is added to the corresponding hull using PyMatGen's \texttt{PhaseDiagram} implementation after applying the same \texttt{MaterialsProject2020Compatibility} correction scheme as for the reference entries \cite{Wang2021_mpcorr}. Structures with an energy above the hull below $0.2$ eV per atom are retained. Dynamical stability is evaluated on the thermodynamically stable structures at the $\Gamma$ point within the harmonic approximation, using the finite-displacement method as implemented in Phonopy \cite{doi:10.7566/JPSJ.92.012001, TOGO20151}, with a $2\times2\times1$ supercell, a displacement distance of $0.01$ \AA{}, and forces obtained from the same ML potential. The acoustic sum rule is applied. A structure is considered to pass the $\Gamma$-point dynamical-stability screening when all optical modes are real, and the three acoustic modes at $\Gamma$ are no more imaginary than $-50$ K \cite{gamma_phonon_50K};  here, the frequency is expressed in units of temperature, with the conversion of $1$ THz $\approx 47.992$ K. 

\noindent\textbf{Stage 7} Finally, novelty is imposed by discarding any remaining structure that the \texttt{StructureMatcher} comparison described above matched to a structure in the training set. These structures are thus identified as ML-screened stable, unique, and novel (ML-S.U.N.).

\par For constrained generation, after the prescreening above, we used the Atomate2 \cite{atomate2} and Jobflow \cite{jobflow} packages to set up and manage an automated DFT workflow to relax the ML-S.U.N. structures that preserve the layer-group symmetry after structural relaxation using ML interatomic potentials. The layer group symmetry is identified by using the Spglib package \cite{spglib} with a precision of 0.1\AA. The DFT relaxations were initialized from the generated structures before structural relaxation using ML interatomic potentials, both to reduce the risk of biasing the optimization toward local minima obtained using ML interatomic potentials and to provide an independent validation of the ML-based screening results. Since these calculations serve as a prescreening step to identify promising candidates rather than a final high-accuracy determination of their electronic ground states, computationally efficient DFT settings are adopted to balance accuracy and throughput. Structures that fail to converge within 60 self-consistent steps or 150 ionic relaxation steps are discarded. Convergence is taken to be reached when the total-energy difference and atomic forces are below $10^{-5}$ eV and $10^{-4}$ eV/\AA, respectively. The DFT-relaxed structures are then checked for monolayer character, duplicate structures, and re-identified layer groups. Details of the DFT calculations are provided in the next section.

\subsection{Details of DFT simulations}
DFT simulations are performed using the Vienna Ab initio Simulation Package (VASP) \cite{PhysRevB.54.11169}. The projector augmented-wave (PAW) method \cite{PhysRevB.50.17953, PhysRevB.59.1758} and Perdew-Burke-Ernzerhof (PBE) implementation \cite{PhysRevLett.77.3865} of the Generalized Gradient Approximation (GGA) are used to describe the effects of core electrons and the exchange-correlation functional, respectively. The energy cutoff is set as $1.3\times E_{\text{max}}$, where $E_{\text{max}}$ is the maximum cutoff energy of the plane-wave basis defined within the pseudopotential. Self-consistent computations are non-spin-polarized with spin-orbit coupling excluded and use a $\Gamma$-point-centered mesh with a $k$-point spacing of 0.15\AA$^{-1}$ in the in-plane directions. Each structure is structurally optimized without imposing spatial symmetry constraints, allowing both the atomic positions and in-plane lattice parameters to relax while keeping the out-of-plane lattice parameter fixed.

\par For the band-structure calculations, a dense $\Gamma$-centered $k$-point mesh with a $k$-point spacing of 0.1\AA$^{-1}$ is used for the self-consistent calculations. We first identify the layer and space groups of the selected DFT-relaxed structures and verify that their symmetry operations coincide, allowing us to symmetrize the DFT-relaxed structures and reduce Brillouin-zone sampling during the self-consistency cycles. The resulting charge density is then used to evaluate the band structure along the chosen $k$-path.

\subsection{Detailed structural parameters of structural motifs}\label{sec:motif_detail}
\par
\begin{figure}[h]
  \centering
  \centering
    \includegraphics[width=\linewidth]{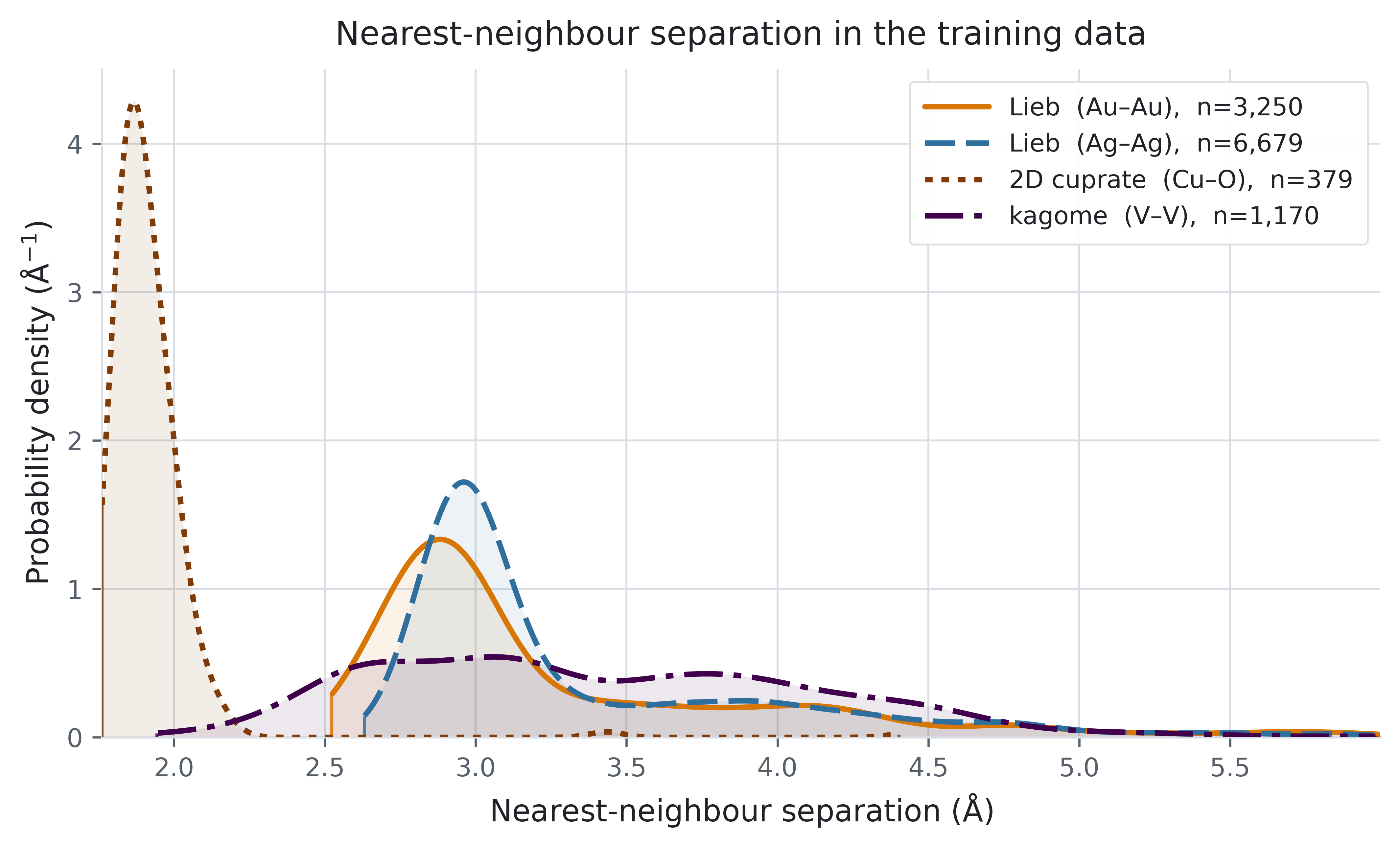}
  \caption{ Distribution of nearest-neighbor separations between the atoms on the Lieb (Au-Au, Ag-Ag), the 2D cuprate (Cu-O), and the kagome (V-V) motifs, estimated from the training set using kernel density estimation (KDE). Here, $n$ denotes the number of nearest-neighbor separation samples used to construct each KDE.
  }
  \label{fig:kde_bond}
\end{figure}

 We present the detailed structural parameters (Table \ref{table:01}) and sublattice information (Table \ref{table:02}) for the Lieb (including 2D cuprate) and kagome lattices, as well as the nearest-neighbor separation distributions associated with each motif (Fig.~\ref{fig:kde_bond}). 

\subsection*{Use of generative AI tools} Claude Code (Anthropic; Opus 4.8, Opus 5, and Opus 5.5) and ChatGPT (OpenAI; GPT-5.6 Sol) were used as AI-assisted software-development tools to implement, debug, and refactor portions of the computational framework, including adapting published methodological components. All methodological choices incorporated into the final framework, mathematical formulations, validation procedures, and scientific interpretations were determined, reviewed, and verified by the authors. The authors take full responsibility for the final code, methodology, results, and conclusions.

\section*{Data Availability}
All crystal structures generated (360,000) with the final model checkpoints, including DFT-relaxed structures from the initial constrained-generation studies that pass the post-DFT screening (43), are available at figshare via \url{https://doi.org/10.6084/m9.figshare.35344378}. The crystallographic information used to construct the layer-group constraints was obtained from \emph{International Tables for Crystallography, Volume E: Subperiodic Groups} \cite{Kopsky2010}. Neither the copyrighted source material nor our internal machine-readable representation of these data is redistributed. The required input schema, together with a synthetic example, is documented on GitHub via \url{https://github.com/lengentyh/SC2DSCG}.

\section*{Code Availability}
The source code is available from GitHub via \url{https://github.com/lengentyh/SC2DSCG}.

\backmatter
\section*{Acknowledgments}
We are grateful to Xiaoting Zhou for insightful discussions in connection with the special lattice models. The work was supported by the National Science Foundation through the Expand-QISE award NSF-OMA-2329067 and benefited from the resources of Northeastern University’s Advanced Scientific Computation Center, the Explorer Cluster, the Massachusetts Technology Collaborative award MTC-22032, and the Quantum Materials and Sensing Institute (QMSI).

\section*{Author Contributions}
Y.-C. H. conceived the project, developed the methodology, designed and validated the computational workflow and AI-assisted computational framework, performed the generative-model calculations and automated DFT simulation workflow, carried out the data analysis, and wrote the paper. Y.-C. H. and T.-W. H. discussed and contributed to the selection of the generative model architecture. Y.-C. H. and Q. Y. discussed the computational workflows and contributed to the design of additional analyses for evaluating model performance. A. B. improved and refined the manuscript, supervised the project, and provided the required computational and funding resources. 

\section*{Competing Interest}
The authors declare no competing interests.

\bibliography{sn-bibliography}


\begin{table}[h]
\caption{Structural parameters of the Lieb and kagome lattices shown in Fig.~\ref{fig:lattices}. Here, $\gamma$ is the angle between the translation vectors $\vec{a}_1$ and $\vec{a}_2$, and $r_{\vec{a}_i}\equiv \|\vec{a}_i\|/d$, where $d$ is the nearest-neighbor separation.}
\renewcommand{\arraystretch}{1.6}\label{table:01}
\begin{tabular}{@{}l|cc@{}}
\toprule
& (a) Lieb lattice
& (b) Kagome lattice
\\
\midrule

$\gamma$
& $90^\circ$
& $120^\circ$
\\

$r_{\vec{a}_1}$
& $2$
& $2$
\\

$r_{\vec{a}_2}$
& $2$
& $2$
\\

$\substack{\text{Crystal}\\\text{system}}$
& tetragonal
& hexagonal 
\\

$\substack{\text{Required}\\ C_n}$
& $C_2,C_4$
& $C_3$
\\

\bottomrule
\end{tabular}
\end{table}

\begin{table}[h]
\caption{Fractional coordinates of the constrained sites in the 2D cuprate, Lieb, and kagome motifs.}
\renewcommand{\arraystretch}{1.6}\label{table:02}
\begin{tabular}{@{}c|ccc@{}}
\toprule
Site & 2D cuprate & $\substack{\text{Lieb lattice} \\ \rm (M = Au, Ag)}$ & Kagome lattice \\
\midrule

1 &
Cu $[\,0\;\;0\;\;\tfrac{1}{2}\,]$ &
M $[\,0\;\;0\;\;\tfrac{1}{2}\,]$ &
V $[\,\tfrac{1}{2}\;\;0\;\;\tfrac{1}{2}\,]$
\\

2 &
O $[\,\tfrac{1}{2}\;\;0\;\;\tfrac{1}{2}\,]$ &
M $[\,\tfrac{1}{2}\;\;0\;\;\tfrac{1}{2}\,]$ &
V $[\,0\;\;\tfrac{1}{2}\;\;\tfrac{1}{2}\,]$ 
\\

3 &
O $[\,0\;\;\tfrac{1}{2}\;\;\tfrac{1}{2}\,]$ &
M $[\,0\;\;\tfrac{1}{2}\;\;\tfrac{1}{2}\,]$ &
V $[\,\tfrac{1}{2}\;\;\tfrac{1}{2}\;\;\tfrac{1}{2}\,]$ 

\\

\bottomrule
\end{tabular}
\end{table}

\setcounter{equation}{0}
\setcounter{figure}{0}
\setcounter{table}{0}

\renewcommand{\theequation}{S\arabic{equation}}
\renewcommand{\thefigure}{S\arabic{figure}}
\renewcommand{\thetable}{S\arabic{table}}
\renewcommand{\bibnumfmt}[1]{[S#1]}
\renewcommand{\citenumfont}[1]{S#1}
\newcommand{\bk}{\boldsymbol\kappa}

\newcommand{\beginsupplement}{%
  \setcounter{equation}{0}
  \renewcommand{\theequation}{S\arabic{equation}}%
  \setcounter{table}{0}
  \renewcommand{\thetable}{S\arabic{table}}%
  \setcounter{figure}{0}
  \renewcommand{\thefigure}{S\arabic{figure}}%
  \setcounter{section}{0}
  \renewcommand{\thesection}{S\Roman{section}}%
  \setcounter{subsection}{0}
  \renewcommand{\thesubsection}{S\Roman{section}.\Alph{subsection}}%
}

\clearpage
\pagebreak
\begin{center}
\textbf{\Large Supplementary Information: 2D-S$^{2}$CG: Structure- and Symmetry-Constrained Two-Dimensional Crystal Generation for Quantum Materials Design}
\end{center}

\section{Occurrence rates of prescribed structural motifs in unconstrained generation campaign}
\par We discuss the occurrence rates of prescribed structural motifs in the training data and unconstrained-generated structures. Low occurrence rates in both cases highlight the inefficiency of obtaining these motifs through unconstrained sampling and motivate the use of constrained generation for targeted materials discovery.
\par We quantify the occurrence of prescribed motifs by identifying configurations that reproduce the target in-plane fractional coordinates within $10^{-3}$. For the out-of-plane (aperiodic) direction, we take the site at $(0,0)$ as the anchor for the 2D cuprate and Lieb motifs and the site at $(1/2,1/2)$ for the kagome motif, and require the out-of-plane coordinates of the remaining motif atoms to lie within $0.5$~\AA{}. We distinguish \textit{exact} matches, which additionally require the prescribed atomic species, from \textit{pattern} matches, which retain only the motif geometry and species pattern. For the 2D cuprate motif, the site at $(0,0)$ must have a different species from the sites at $(1/2,0)$ and $(0,1/2)$, while the latter two share the same species;  for the Lieb and kagome motifs, all sites are required to contain the same atomic species.
\begin{figure}[h]
\centering
  \centering
    \includegraphics[width=\linewidth]{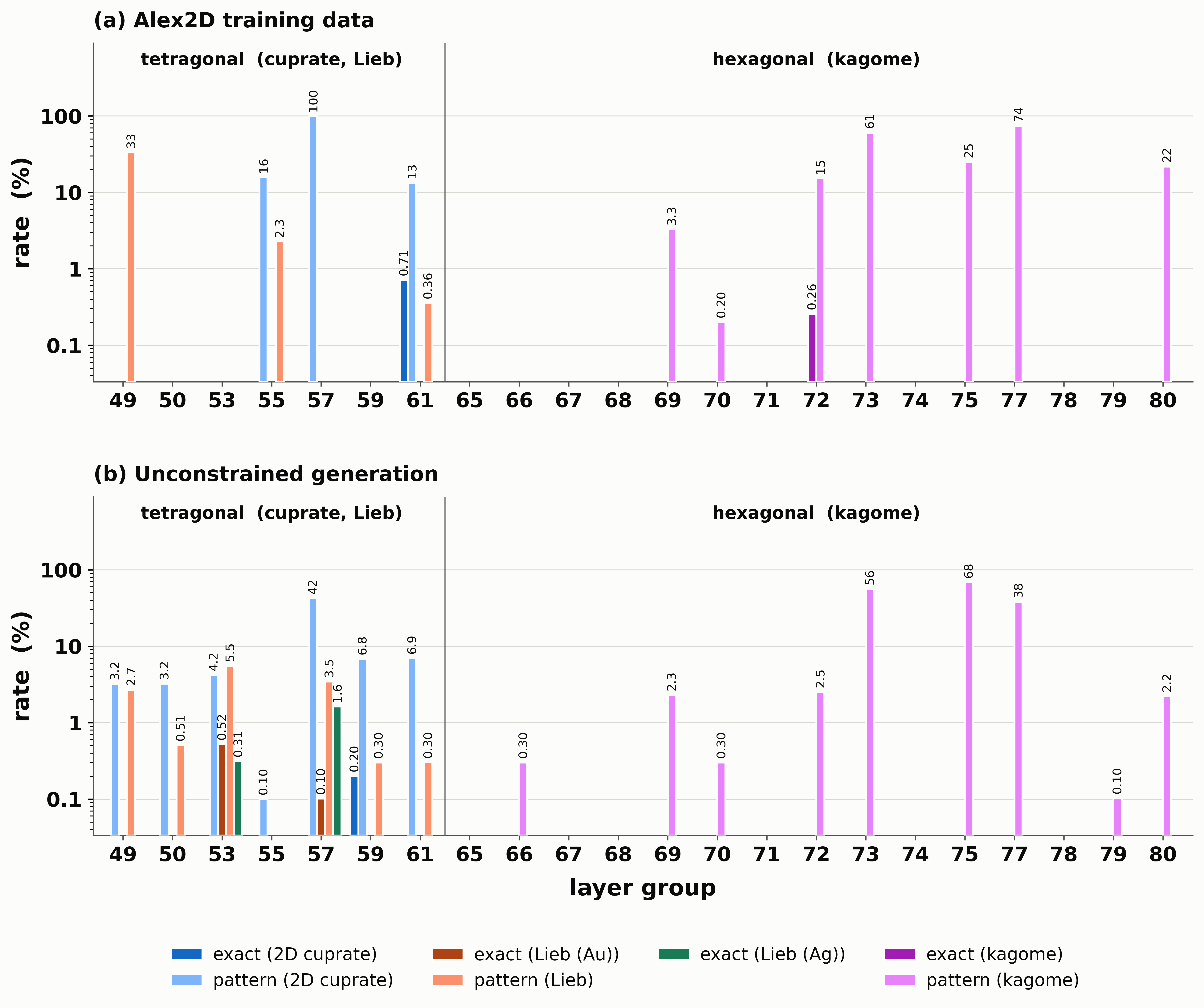}
  \caption{ Layer-group-resolved occurrence rates of prescribed structural motifs in (a) the Alex2D training data and (b) unconstrained generation. \textit{Exact} matches require matches of both target geometry and atomic species, while \textit{pattern} matches retain only the patterns of geometry and species occupancy. Total rates quoted in the text are aggregates over all compatible layer groups.
  }
  \label{fig:motif_rate_SM}
\end{figure}

\par Each motif is evaluated within the layer groups compatible with it: the cuprate and Lieb motifs within the tetragonal layer group 49, 50, 53, 55, 57, 59, and 61 and the kagome motif within the trigonal and hexagonal layer groups 65--75 and 77--80. A sampling budget of 1,000 structures per layer group is used for the unconstrained-generation analysis. Exact motif occurrences are rare in both the training data and unconstrained-generated structures. In the training data, the 2D cuprate and kagome motifs appear at rates of only 0.36\% (4/1105) and 0.02\% (2/8345), respectively, with no exact Au- or Ag-based Lieb motifs. In unconstrained-generated structures, rates of exact matches remain similarly low: 0.03\% (2/7351) for the 2D cuprate, 0.08\% (6/7351) for Lieb (Au), 0.26\% (19/7351) for Lieb (Ag), and 0\% (0/13195) for kagome. The number of usable generated structures is slightly smaller than the nominal sampling count since structures are excluded when their out-of-plane coordinates cannot be consistently restricted within the empirical distributions of the corresponding layer-group and Wyckoff classes in the training data. By contrast, the corresponding geometry-only patterns occur more frequently, with rates of 16.38\%, 0.81\%, and 4.35\% in the training data for 2D cuprate, Lieb, and kagome motifs, respectively, and 8.98\%, 1.70\%, and 8.31\% in unconstrained generation. The layer-group-resolved rates are shown in Fig.~\ref{fig:motif_rate_SM}. The higher pattern-only rates reflect that these geometries can coincide with symmetry-compatible Wyckoff configurations, without enforcing the required atomic species. The very low exact-motif rates highlight the inefficiency of obtaining the candidate 2D crystals with targeted structural motifs through unconstrained sampling and motivate the use of constrained generation.

\section{Validation of candidates from the initial constrained-generation campaign}
\par The selected candidates discussed in the main text were identified during an initial constrained-generation campaign. Subsequent validation of the implementation revealed inconsistencies in the preprocessing and symmetry-handling procedures that affected the training representation and the treatment of specific layer groups. These issues were corrected before retraining the final model, and all quantitative generation and screening statistics reported in the main text were recomputed using the corrected model. The corrections leave the downstream stability and S.U.N. (Stable, Unique, and Novel) performance broadly unchanged. Specifically, the validity rate changes from 60.88\% to 54.27\%, and the fraction passing dense-packing, monolayer, and duplicate screening changes from 40.88\% to 34.19\%. These opposing changes, however, substantially compensate each other at later stages: the ML-relaxation convergence rate changes from 91.44\% to 95.35\%, the fraction satisfying both the energy- and $\Gamma$-point phonon-stability criteria remains nearly unchanged (44.08\% to 44.77\%), and the overall S.U.N. rate is nearly unchanged, with the final number of S.U.N. structures decreasing by less than 1.42\% of the total number of generated structures. A more significant effect is on constrained generation in specific layer groups: for the kagome motif, layer groups 67, 69, and 78 were missed in the initial compatibility analysis and therefore not sampled, while the compatible layer-group sets for the Lieb and 2D cuprate motifs were unchanged.

\par The validity of an individual candidate, however, can be reassessed independently of the sampling statistics of the model that originally generated it. We therefore re-examined all 43 candidates retained from the initial campaign using the final post-DFT screening workflow. All 43 continue to satisfy the final screening criteria, and their as-generated and DFT-relaxed structures are unchanged. This includes all selected candidates used for the electronic-structure analysis in the main text. These structures are therefore retained as illustrative examples of the motif-derived electronic structures accessible through constrained generation and are not used in the quantitative evaluation of the final model. Thus, this revised classification does not affect the band-structure results discussed in the main text.

\section{Orbital decomposition of $\mathrm{Cs_2Rb_2Au_3}$ bands}

\begin{figure}[h]
  \centering
  \centering
    \includegraphics[width=\linewidth]{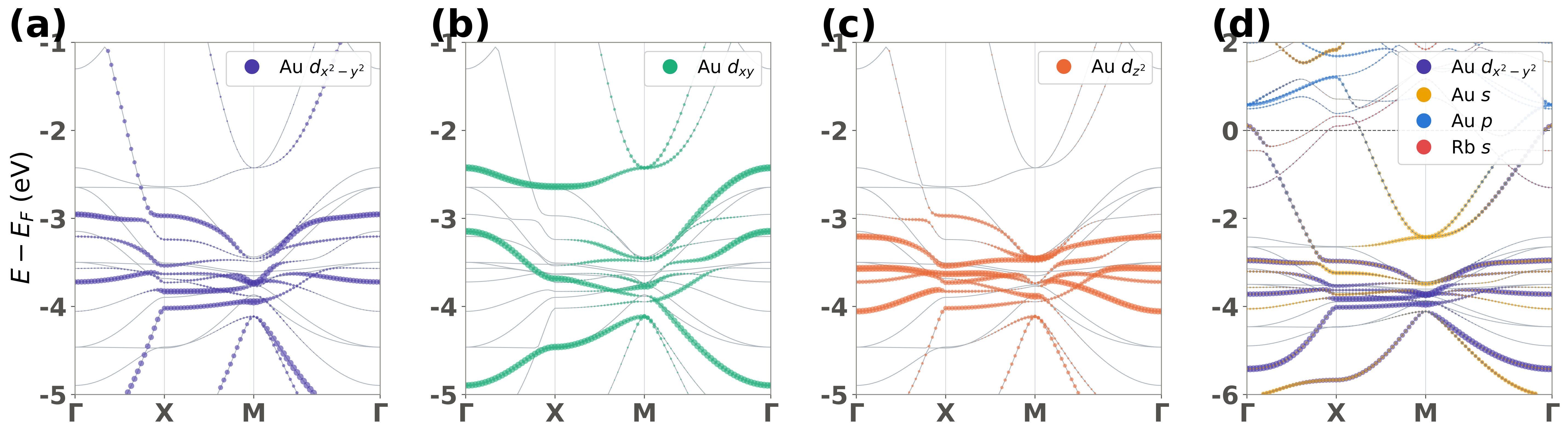}
  \caption{ Orbital decomposition of $\mathrm{Cs_2Rb_2Au_3}$ bands: \textbf{(a)} $d_{x^2-y^2}$, \textbf{(b)} $d_{xy}$, and \textbf{(c)} $d_{z^2}$ orbitals of Au. \textbf{(d)} $s$ orbitals of Au and Rb and Au-$p$ orbitals.
  }
  \label{fig:BS_SM}
\end{figure}


\end{document}